\documentclass[aps,twocolumn,superscriptaddress,secnumarabic,amssymb, amsmath,nobibnotes, aps, prx, floatfix]{revtex4-2}

\usepackage{graphicx}
\usepackage{dcolumn}
\usepackage{bm}
\usepackage{color}
\usepackage{natbib}
\usepackage{longtable}
\usepackage{url}
\usepackage{multirow}
\usepackage{bm}

\begin{document}

\title{Local electronic states of ordered and disordered Kondo insulator YbB$_{12}$(001) surfaces }



\author{Toshio Miyamachi}
\email{toshio.miyamachi@imass.nagoya-u.ac.jp}
\affiliation{Institute for Solid State Physics, The University of Tokyo, Kashiwa, Chiba 277-8581, Japan}
\affiliation{Institute of Materials and Systems for Sustainability, Nagoya University, Nagoya, Aichi 464-8601, Japan}

\author{Kota Iwata}
\affiliation{Institute for Solid State Physics, The University of Tokyo, Kashiwa, Chiba 277-8581, Japan}

\author{Takushi Iimori}
\affiliation{Institute for Solid State Physics, The University of Tokyo, Kashiwa, Chiba 277-8581, Japan}

\author{Shunsuke Yoshizawa}
\affiliation{Center for Basic Research on Materials, National Institute for Materials Science (NIMS), Tsukuba, Ibaraki, 305-0047, Japan}

\author{Yoshiyuki Ohtsubo}
\affiliation{Graduate School of Frontier Biosciences, Osaka University, Suita, Osaka 565-0871, Japan} 
\affiliation{Department of Physics, Graduate School of Science, Osaka University, Toyonaka, Osaka 560-0043, Japan}

\author{Takuto Nakamura}
\affiliation{Department of Physics, Graduate School of Science, Osaka University, Toyonaka, Osaka 560-0043, Japan}

\author{Shin-ichi Kimura}
\affiliation{Graduate School of Frontier Biosciences, Osaka University, Suita, Osaka 565-0871, Japan} 
\affiliation{Department of Physics, Graduate School of Science, Osaka University, Toyonaka, Osaka 560-0043, Japan}

\author{Fumitoshi Iga}
\affiliation{College of Science, Ibaraki University, Mito, Ibaraki 310-8512, Japan}
\affiliation{Institute of Quantum Beam Science, Ibaraki University, Mito, Ibaraki 310-8512, Japan}

\author{Fumio Komori}
\email{komori@issp.u-tokyo.ac.jp}
\affiliation{Institute for Solid State Physics, The University of Tokyo, Kashiwa, Chiba 277-8581, Japan}
\affiliation{Institute of Materials and Systems for Sustainability, Nagoya University, Nagoya, Aichi 464-8601, Japan}
\affiliation{School of Materials and Chemical Technology, Institute of Science Tokyo, Yokohama, Kanagawa 226-8502, Japan}


\date{\today}

\begin{abstract}

Local atomic and electronic structures of the YbB$_{12}$(001) surfaces are studied by scanning tunneling microscopy and spectroscopy at low temperatures for revealing the  hybridized surface electronic states. The surface was prepared by annealing in an ultrahigh vacuum at 1200$^{\circ}$C for one hour. The annealing process preferentially removed the surface Yb atoms, and the surface exhibits a homogeneous $c$(2$\times$2) structure. On the inhomogeneous surface prepared by 1400$^{\circ}$C annealing for several seconds, there are three types of local $c$(2$\times$2) structures. The local tunneling spectra at 5 K near the Fermi energy on the surfaces exhibit characteristic features consisting of a co-tunneling lineshape due to the Kondo lattice formation and an additional central peak. On the homogeneous surface, the shape of the central peak depends on the tip-surface distance, suggesting the $f$-$d $ hybridized nature of the surface electronic states.
\end{abstract}

\maketitle




\section{Introduction}
\indent 

Among the strongly correlated electron systems,  Kondo insulator is one of the intensively studied systems where the correlation plays very important roles in their low temperature physical properties \cite{Tsunetsugu,Riseborough}.  The strong electron correlation of the Kondo effect makes bulk bandgap at low temperature. This system has recently attracted much attention because a metallic and spin-polarized surface state appears in the band gap depending on the parity eigenvalues of the bulk electronic states \cite{Coleman1,Coleman2}.  Kondo insulator with such surface states is called a topological Kondo insulator (TKI). Samarium hexaboride (SmB$_{6}$) and ytterbium dodecaboride (YbB$_{12}$) are two of the TKI candidates. A topological surface state in the bandgap due to the 4$f$-5$d$ hybridization is commonly expected on the (001) surface of the both crystals while the origin of the topological surface electronic state is different; YbB$_{12}$ crystal is considered \cite{Weng} to be a topological crystalline insulator \cite{Fu}, while a nontrivial Z$_2$ topological electronic state is expected in SmB$_{6}$ \cite{Takimoto}. 

Since the proposal of TKI \cite{Coleman1}, electronic properties of these two borides have been investigated by various methods. Similarities and differences in the bulk electronic properties of both systems have been reported so far. In particular, opening of bulk bandgap is commonly confirmed at low temperatures \cite{Coleman2,Okawa} and it has been shown that low-temperature electronic transport is dominated by the surface-state conduction  \cite{Coleman2, Sato}. Therefore, it is essential to evaluate the surface state.

In-gap surface states of SmB$_{6}$ have been experimentally studied using surface-sensitive methods in ultrahigh vacuum (UHV); scanning tunneling spectroscopy (STS) \cite{Roessler1, Ruan, Roessler2, Jiao, Miyamachi, Sun, Jiao2, Herrmann, Pirie1, Matt, Crivillero, Wirth, Pirie2} and angle-resolved photoelectron spectroscopy (ARPES) \cite{Miyazaki, Xu1, Jiang, Xu2, Ellguth, Rader, Ohtsubo1, Miao, Ohtsubo2}. By combining the STS and ARPES results of the cleaved surfaces, existence of an in-gap state at the surface has been established \cite{Wirth} while the origin of the state is still under debates \cite{Blason}. It has been clarified that the spectral features in both STS and ARPES are highly dependent on the termination of the surface \cite{Herrmann,Matt,Wirth}. Moreover in the scanning tunneling microscopy (STM) and STS studies, point defects at the surface alter the local spectral features depending on the distance from the defect on the surfaces prepared both by the repeated ion-sputtering and annealing \cite{Miyamachi} and by cleaving \cite{Pirie2}. This result indicates the importance of the local surface characterization by STM for discussing the origin of the in-gap states even if it is of topological origin \cite{Wang}. It is also important to prepare a homogeneous surface over the area studied in the case of ARPES. In contrast to SmB$_{6}$, ARPES studies of the YbB$_{12}$ surface were reported only from one group \cite{Hagiwara1,Hagiwara2}. Furthermore, STM/STS studies are still lacking while the comparison using planner tunneling spectroscopy was reported for SmB$_{6}$ and YbB$_{12}$ \cite{Gupta}. 

\begin{figure}[tb]
\includegraphics[width=6cm]{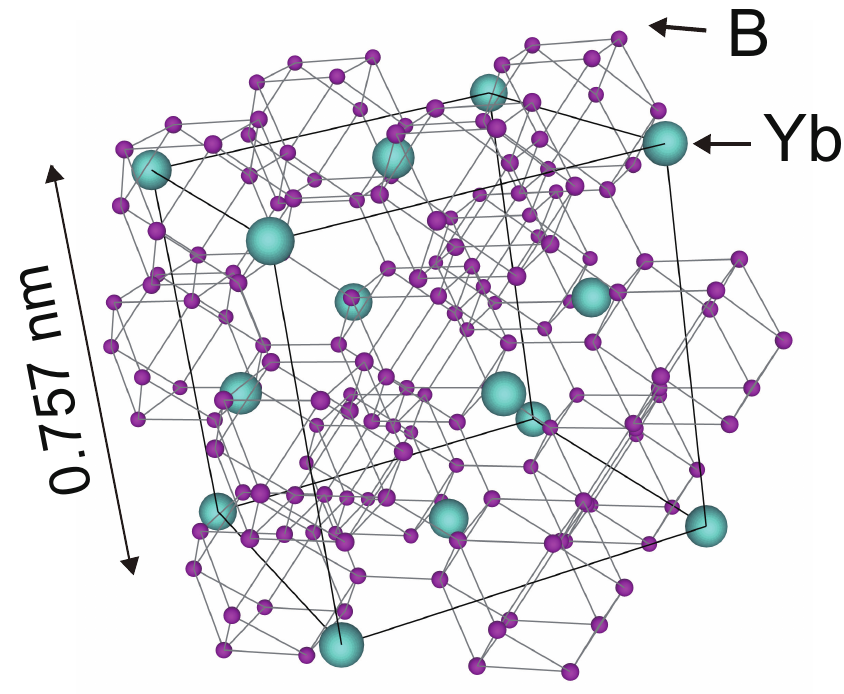}
\caption{A schematic model of the YbB$_{12}$ crystal  consisting of the Yb atoms and  B$_{12}$ cuboctahedrons. The illustration was prepared using VESTA \cite{VESTA}.
}
\end{figure}

In the present study, we successfully prepared a well-ordered homogeneous (001)-$c$(2$\times$2) surface of an YbB$_{12}$ single crystal by annealing in UHV. We measured STS at 5 K on both the homogeneous and inhomogeneous YbB$_{12}$(001)-$c$(2$\times$2) surfaces. The spectral features depend not only on the local surface structure but also on the tip-surface distance. The observed spectrum on the homogeneous surface is decomposed into a co-tunneling lineshape characteristic of the $f$-$d$ hybridization due to the Kondo lattice formation and a peak consisting of in-gap surface states.

\section{Sample and Methods}
In the experiments, we used a single crystalline YbB$_{12}$ grown using a floating-zone method. The crystal structure consisting of Yb atoms and  B$_{12}$ cuboctahedrons is schematically illustrated in Fig. 1. The crystal symmetry is cubic. The (001) crystal surface was polished by diamond powder before the annealing in UHV. Clean YbB$_{12}$(001) surfaces were prepared by two annealing conditions in a UHV preparation chamber. The final annealing conditions were either at 1200$^{\circ}$C for one hour to prepare the homogeneous surface or flash at 1400$^{\circ}$C for several seconds. In the latter case, before the final annealing, we repeated flash annealing to lower temperatures than the final annealing temperature as in the previous ARPES studies \cite{Hagiwara1, Hagiwara2}. 

The STM/STS measurements were performed at 5 K and  80 K in UHV using a commercial low temperature STM (Omicron, Germany) with a Nanonis SPM control system (Specs, Germany) after transferring the sample from the UHV preparation chamber. The images observed by a constant current mode are shown.  For STS, we used a lock-in amplifier with bias voltage modulation. The modulation frequency was 719 Hz,  and the amplitude was 1 mV at 5 K and 20 mV at 80 K.  The images and data were analyzed using WSxM \cite{WSxM}, Gwyddion \cite{Gwy} and Igor Pro (Wavemetrics, USA) software.

\begin{figure*}[t]
\includegraphics[width=14cm]{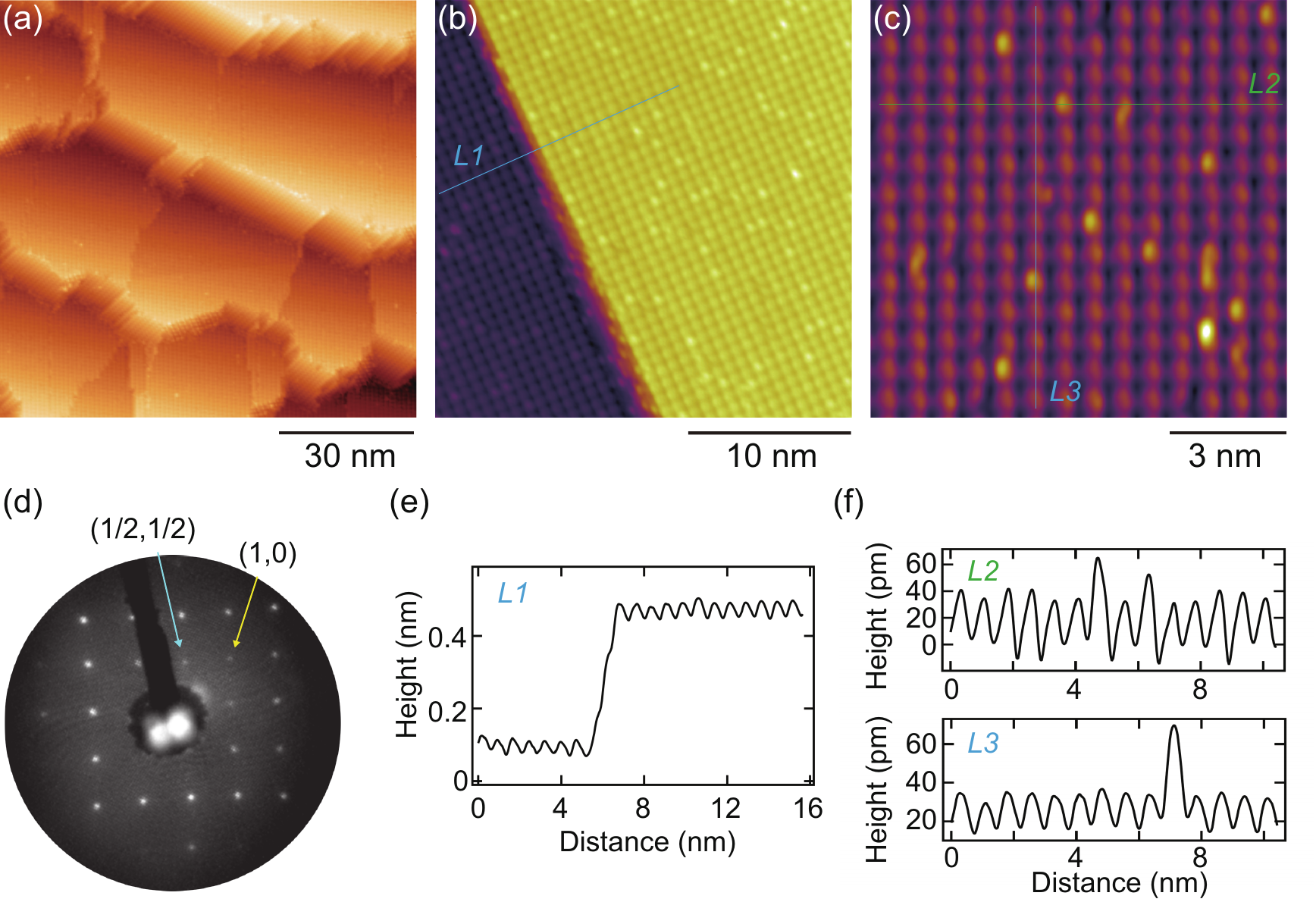}
\caption{(a-c) STM images of the  YbB$_{12}$(001) surface, which was observed after annealing at 1200$^{\circ}$C for one hour. The image (a) shows the step-and-terrace structure with various step height and flat terrace. Atomic-size protrusions are seen on the terrace as in (b,c). The sample bias voltage and the tunneling current are 0.5 V and 2 nA for (a), and 1 V and 0.1 nA for (b,c). (d) LEED pattern observed on the surface. The electron energy was 53.5 eV. The pattern indicates a $c$(2$\times$2) arrangement of the surface atoms. (e) Height profile along the line $L1$ of the STM image in (b). (f) Height profiles along the lines $L2$ and $L3$ of the STM image shown in (c) The origin of the vertical axis is common for the two profiles.
}
\end{figure*}

\section{Results and Discussion}
\subsection{Surface atomic structure}

\begin{figure*}[t]
\begin{center}
\includegraphics[width=14cm]{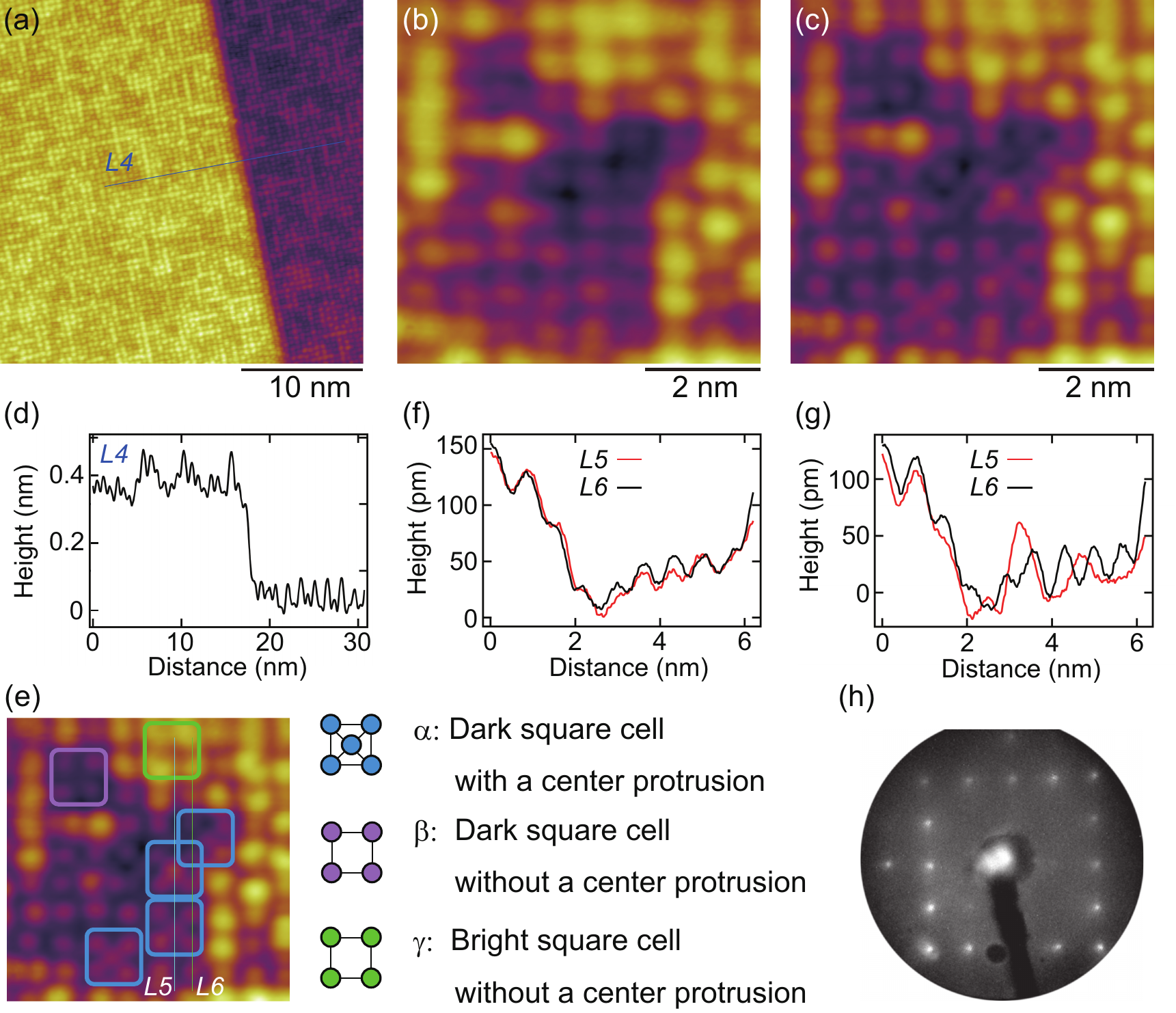}
\end{center}
\caption {(a) STM image of the  YbB$_{12}$(001) surface, which was observed after flash annealing at 1400$^{\circ}$C for a few second.  Atomic-size protrusions  are seen on the two terraces separated by a step. The tunneling current was 0.1 nA and $V_{b}$ = 0.3 V.  (b,c) Magnified STM images of the same surface area with $V_{b}$ = $-$ 0.1 V (b)  and $-$ 0.4 V (c). In (c), protrusions can be seen at some of the centers in square cells of the low  protrusions while no center protrusions are seen at the same places in the image shown in (b). The tunneling current was commonly 0.2 nA. (d) Height profile of the STM image shown in (a) along the line $L4$ in (a). (e) Three kinds of square cells of the low (dark) protrusions, blue ($\alpha$) and purple ($\beta$), and high (bright) protrusions, green ($\gamma$), overlapped on the STM image shown in (c).  Schematic models of these cells are given in the right of the STM image. (f) Height profiles of the STM image in (b) along the lines $L5$  and $L6$ shown in (e). The red curve is on $L5$ and the black curve on $L6$. (g)  Height profiles of the STM image shown in (c) along the lines $L5$ and $L6$ in (e). The red curve is on $L5$ and the black curve on $L6$.  (h) LEED pattern of the surface. The electron energy was 55 eV. The pattern indicates a $c$(2$\times$2) arrangement of the surface atoms.
}
\label{f3}
\end{figure*}

We show STM topographic images of the surface prepared by the final annealing at 1200$^{\circ}$C for one hour in Figs. 2(a)-2(c).  The surface exhibits a step-and-terrace structure, and the atomic-size protrusions are squarely and almost homogeneously arranged on the terrace.  (See also Fig. 9 in Appendix D.) The apparent heights of the major protrusions are almost the same while there are some protrusions with higher apparent heights than the major protrusions. This suggests the major surface atoms are homogeneously terminated. The result of low energy electron diffraction (LEED) shown in  Fig. 2(d) indicates a $c$(2$\times$2) surface symmetry. Hereafter, we call this surface Surface\#1. The distance between the adjacent two major protrusions is about 0.76 nm, and the single step height is about 0.38 nm as in the height profiles across the step and on the terrace shown in Figs. 2(e) and (f).  

The ideal YbB$_{12}$(001)-1$\times$1 surface consists of  the squarely arranged Yb atom and B$_{12}$ cuboctahedron as show in Fig. 1.  Here, the size of the surface 1$\times$1 square unit cell is 0.54$\times$0.54 nm$^2$. 
The  inter-protrusion distance and step height observed by STM are consistent with the $c$(2$\times$2) arrangement of the Yb atoms or B$_{12}$ cuboctahedrons on the (001) surface of the YbB$_{12}$ crystal with the lattice constant, 0.757 nm.  The $c$(2$\times$2) square unit cell is rotated by 45$^{\circ}$ with respect to the 1$\times$1 square unit cell, and its size is 0.757$\times$0.757 nm$^2$. 

According to the results of the photoelectron spectroscopy of the same single crystal YbB$_{12}$ \cite{Hagiwara2}, amount of the surface Yb atoms decreases with increasing the annealing temperature. The Yb atoms at the surface preferentially desorb during the annealing process above 1000$^{\circ}$C, and thus the observed protrusion is attributed to the surface B$_{12}$ cuboctahedron. For making the  $c$(2$\times$2) arrangement, the B$_{12}$ cuboctahedrons should be partially decomposed by the annealing process, and parts of the B atoms desorb from the surface.

The STM image shown in Fig. 2(b) and the height profile shown in Fig. 2(e) indicate that the step edge is not sharp and inhomogeneous. This can be attributed to the decomposed B and/or Yb atoms adsorbed at the step edges. It is also possible that the parts of the decomposed B and/or Yb atoms remain on the surface and make the higher protrusions observed on the terrace in Figs. 2(c) and 2(f)  than the major protrusions. In Fig. 2(f), we show height profiles along the two lines in Fig. 2(c). Height profiles on the lines including various minor protrusions are given in Appendix A.

Topographic STM images of the surface prepared by the flash annealing at 1400$^{\circ}$C for a few second are shown in Figs. 3(a)-3(c). In Fig. 3(a), atomic protrusions are seen on the two terraces separated by an atomic height step.  In contrast to Surface\#1, the apparent height of the protrusions is largely distributed on the surface, and is classified roughly into two categories: high and low. These features are also seen in Fig. 3(d) which displays the height profile of the image along $L4$ in Fig. 3(a). Hereafter, we call this surface Surface\#2. 

Figures 3(b) and 3(c) are magnified STM topographic images of the same area with two different values of the sample bias voltage, $V_{b}$, $-$ 0.1 V and $-$ 0.4 V, respectively. The protrusions are squarely arranged on the terrace in Fig. 3(b) as those on Surface\#1 while we notice disorder in the arrangement. In the STM image for $V_{b}$ = $-$ 0.4 V (Fig. 3(c)), some square cells consisting of four low protrusions have an additional protrusion at the center of the cell. 

In Fig. 3(e), three kinds of the typical square cells are marked for clarity. Here, the STM image shown in Fig. 3(e) is the same as that in Fig. 3(c).  The blue and purple ($\alpha$, $\beta$) marks on the image indicate cells of the low protrusions with and without the center protrusion in Fig. 3(c), and the green ($\gamma$) mark a cell of the high protrusions. Schematic models of these cells are given in the right of the STM image in Fig. 3(e). The atomic arrangement in the $\alpha$ cell model corresponds to the surface 1$\times$1 structure, and that in the $\beta$ and $\gamma$ to the $c$(2$\times$2) structure.

The apparent height of the center  protrusions  in Fig. 3(c) is  distributed as well as the other protrusions. In contrast, no center protrusion is seen in the square cell of this surface  in the image at $V_{b}$ = $-$ 0.1 V. These features are also exhibited in the height profiles shown in Fig. 3(f) and Fig. 3(g) for Fig. 3(b) and Fig. 3(c), respectively. Here, the profiles are on the lines, $L5$ and $L6$ shown in Fig. 3(e). The line $L5$ is on the center protrusions in Fig. 3(c). The local electronic state at the center protrusion is different from that of the $c$(2$\times$2) squarely-arranged protrusions. This means that the local electronic states of the protrusions are inhomogeneous on this surface. The LEED pattern for this surface also shows a $c$(2$\times$2) ordering of the surface atoms as in Fig. 3(h) while the spots are broader than those shown in Fig. 2(d), consistently indicating the surface inhomogeneity. The present STM studies reveal the nature of the local atomic disorder on Surface\#2. 

All the above results for Surface\#2 imply that the surface structure is more inhomogeneous than that on Surface\#1. The thermal diffusion/decomposition/desorption processes of the Yb and B atoms determine the surface orderliness. The atomic-scale protrusions of different apparent heights observed on Surface\#2 suggest that the inhomogeneous atom processes induced by the high temperature and short-time annealing led to differences in the degrees of decomposition of the B$_{12}$ cuboctahedrons and configuration of the surrounding Yb atoms. This would cause various local electronic states on the surface.  In contrast, the observed apparent height of the major protrusions on Surface\#1 is homogeneous. The prolonged and low-temperature annealing promotes the atom diffusion to the energetically most stable site with moderate desorption, and is essential for preparing a homogeneous and well-ordered surface as Surface\#1.

\subsection{Local electronic states}

\begin{figure}[tb]
\begin{center}
\includegraphics[width=4.5cm]{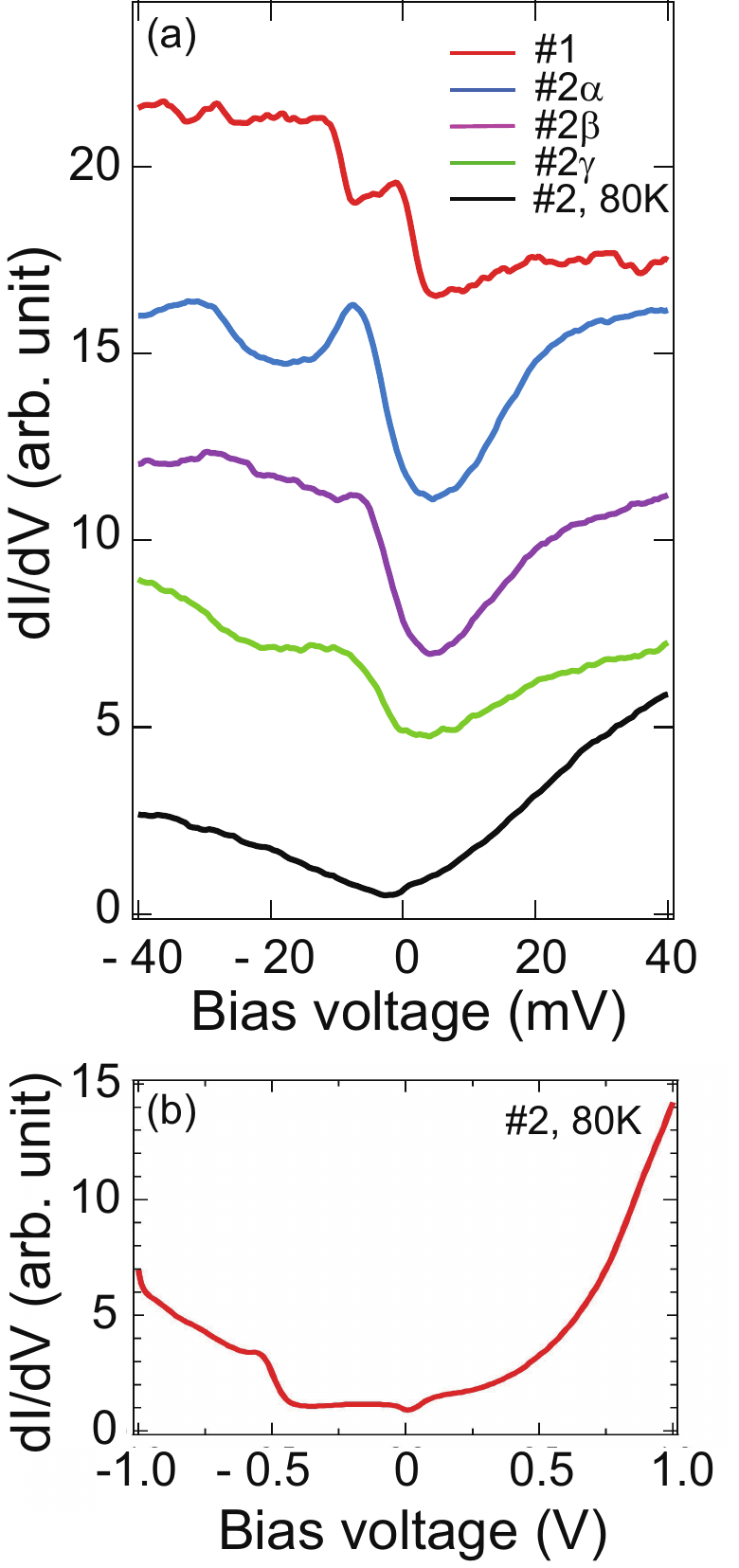}
\end{center}
\caption {(a) Tunneling spectra on Surface\#1 (red curve) at 5K, on the three kinds of the local surface structures of Surface\#2 in Fig. 3(e), $\alpha$, $\beta$ and $\gamma$, at 5 K (blue, purple and green curves), and on  Surface\#2 at 80 K (black curve).  On the Surface\#1, the spectrum on a well-ordered area is shown, and on  Surface\#2 at 80 K spatially averaged spectrum. The STM tip was fixed using  $V_{b}$ = + 40 mV and the tunneling current 10 nA. (b) Spatially-averaged spectrum on  Surface\#2 at 80 K in a wide bias voltage range. The STM tip was fixed using  $V_{b}$ = $-$ 1.0 V and the tunneling current 10 nA.
}
\label{f4}
\end{figure}

In this subsection, we discuss the local tunneling spectra on Surface\#1 and Surface\#2. In Fig. 4(a), typical spectra at 5 K on the ordered area of Surface\#1 and on the three kinds of the local structures, $\alpha, \beta$ and $\gamma$ for Surface\#2 are shown in the $V_{b}$ range between $-$ 40 and 40 mV. It is noted that the spectra on the ordered area of Surface\#1 are homogeneous. The spectra commonly exhibit two peaks/shoulders, one of which is just below $V_{b}$ = 0 mV while the detailed spectral features depend on the local atomic structures. The spectral feature can be interpreted as the combination of the Kondo lattice state and a surface state in the $f$-$d$ hybridization gap as below. 

The bottom curve in Fig. 4(a) is a typical spatially-averaged spectrum at 80K for Surface\#2. It has only one broad dip centered around $V_{b}$ = $-$ 2 mV. A typical spatially-averaged and wide-range $dI/dV$ curve at 80 K on Surface\#2 is shown in Fig. 4(b), where two spectral features around $V_{b}$ = 0 and $-$ 0.5 V are noticeable. The former is attributed to the Kondo lattice state at the Fermi energy ($E_{F}$).  A peak feature was also observed around $V_{b}$ =  $-$ 0.5 V  in the spectrum for  Surface\#1 at 5 K as in Fig. 10 of Appendix D. In the previous results of photoemission spectroscopy \cite{Yamaguchi}, there was no clear change in the density of states at 0.5 eV below $E_{F}$. Thus, this could be due to a surface state. 

\begin{figure}[tb]
\begin{center}
\includegraphics[width=4.5cm]{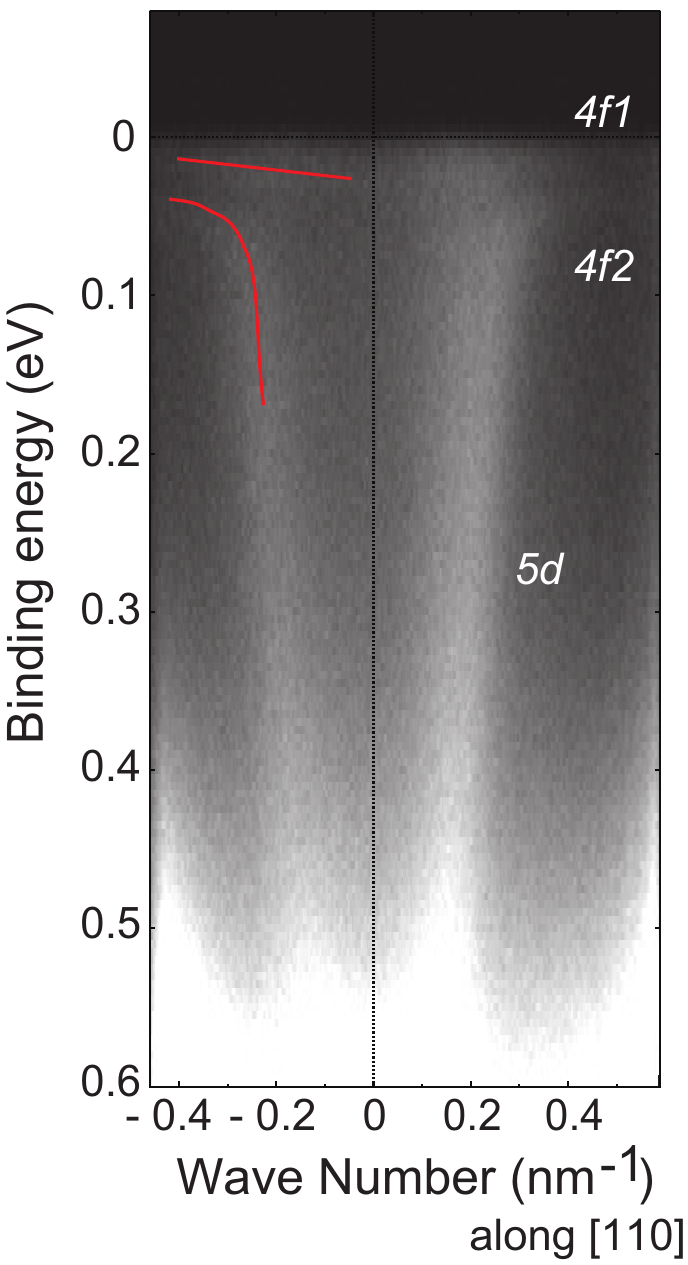}
\end{center}
\caption {ARPES band image of the surface prepared by 1100$^{\circ}$C annealing for one hour in UHV. Two $4f$ heavy bands, $4f1$ and $4f2$ and a $5d$ band are seen in the image. Red curves are eye guides for these bands. The measurement conditions are given in Appendix B.
}
\label{fig5}
\end{figure}

In the Kondo lattice systems, the increase of the density of states due to the Kondo effect around $E_{F}$ appears as a co-tunneling lineshape \cite{Maltseva, Figgins, Wolfle, Benlagra}. Here, we consider two tunneling paths from the conduction band and from the Kondo-lattice heavy electron band. According to the band calculation of YbB$_{12} $ \cite{Weng}, there are 4$f$ heavy electron bands and a 5$d$ conduction band as well as the surface bands in the energy range of the present experimental data. The 4$f$ and 5$d$ bands were actually observed by ARPES below $E_{F}$ for the sample prepared by a method similar to that of Surface\#2 \cite{Hagiwara1}. The ARPES result of the sample prepared by a method similar to that of Surface\#1 also exhibits the 4$f$ and 5$d$ bands as in Fig. 5. Thus, we adopt the co-tunneling lineshape to the observed spectra. It is noted that the band image  shown in Fig. 5 is not significantly different from those reported in the reference \cite{Hagiwara1}. Further high resolution  measurements are necessary for discussing the electronic states related to the Kondo lattice around $E_{F}$ in detail using ARPES results.

The shape of the co-tunneling spectrum can be phenomenologically analyzed by using the following Fano lineshape. 

\begin{equation}
\label{eq1}
\frac{dI}{dV} = A_{0}+A_{1}\frac{(\epsilon+q)^{2}}{\epsilon^{2}+1},
\end{equation}
\\ 
where $\epsilon$ is the normalized energy given as
\begin{equation}
\label{eq2}
\epsilon = \frac{eV_{b}-E_{0}}{\Gamma}.
\end{equation}

\noindent In eq.1, $q$ is the form factor depending on the detail of co-tunneling process, and $A_{0}$ and $A_{1}$ constants. In eq.\;2, $E_{0}$ is the center energy and $\Gamma$ the half width at half maximum of the curve.  The simple dip structure of the tunneling spectrum at 80 K in Fig. 4 can be regarded as a co-tunneling lineshape. The width of the broad curve is consistent with the Kondo temperature around 200 K of bulk YbB$_{12}$.

The tunneling spectrum at the bottom of  Fig. 6(a) is a zoomed-in central part of the spectrum for  Surface\#1 shown in Fig. 4(a). The blue curve below the spectrum is the co-tunneling lineshape fitted to the experimental result. Here, at 5 K, in addition to the broad co-tunneling lineshape, another spectral feature exists in the vicinity of $E_{F}$. By subtracting the co-tunneling lineshape, the remaining data exhibit an asymmetric peak feature, which we call the central peak.  This peak can be attributed to surface states in the bulk 4$f$-5$d$ hybridization gap as in the case of the SmB$_{6}$(001)  surface \cite{Jiao,Pirie1}.

On Surface\#2, it is noticeable that the central peak is the most prominent with the narrowest width at the position $\alpha$  (see Fig. 4(a)). The peak width is further narrower for Surface\#1 than that for Surface\#2. The observed local-structure dependence suggests a significant contribution of the local atomic structure to the hybridization and surface state. 

\begin{figure}[tb]
\begin{center}
\includegraphics[width=8cm]{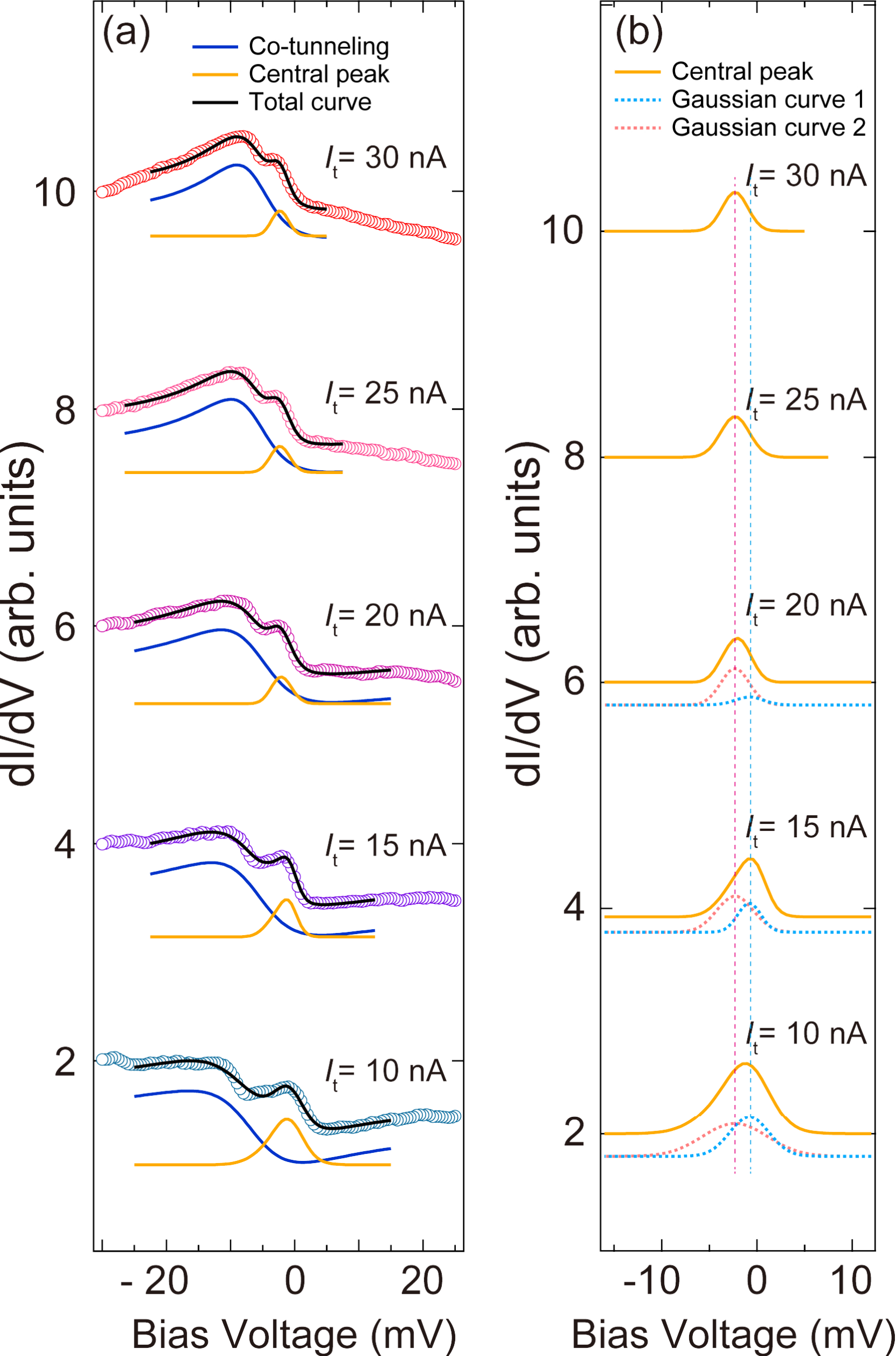}
\end{center}
\caption{(a) Tip-surface-distance dependence of the tunneling spectra on Surface\#1. The observed spectra, indicated by open circles, systematically change with decreasing the distance, or increasing the tunneling current $I_{t}$ used for fixing the tip position during the measurements.  Each experimental spectrum was fitted to the sum of two Gaussian curves and the co-tunneling curve. Yellow and blue curves represent the sum of the two Gaussian curves and the co-tunneling curve, respectively, and  black curve the sum of the three curves.  (b) The fitted central curve (yellow) and the decomposition of the central curve into the two Gaussian curves 1(cyan) and 2 (magenta). Vertical dotted lines represent the peak positions of the two Gaussian curves. } 
\label{f6}
\end{figure}

The tunneling spectra at 5 K were further studied by varying the tip-surface distance \cite{Takahashi, Ienaga} on Surface\#1 to separate the surface state from the hybridization gap feature.  Details of the measurements and the spatial homogeneity of the spectra are shown in Appendix C. The additionally observed four spectra are also shown in Fig. 6(a). Here, the tip-surface distance was decreased by 0.08 nm by increasing the tunneling current $I_{t}$, used for fixing the tip position during the STS measurements, from 10 to 30 nA. With decreasing the distance, the co-tunneling lineshape becomes dominant and the shape of the central peak changes.

We fitted each spectrum to the sum of two Gaussian curves in the central peak region and the co-tunneling lineshape. Here, two Gaussian curves were used for simplicity because the central peak for the bottom curve in Fig. 6(a) is asymmetric. The peak positions of the two Gaussian curves were fixed commonly to the five spectra. The overall and fitted co-tunneling curves are given in Fig. 6(a), and the central peaks and fitted two Gaussian curves are shown separately in Fig. 6(b). 
With  decreasing  the tip-surface distance, the fitting parameter $q$ for the co-tunneling lineshape decreases from $-$ 0.9 to $-$2.1, and the Gaussian curve with the lower $V_{b}$ peak position becomes dominant. The former result is consistent with the increase of the tunneling amplitude to the localized 4$f$ state in the co-tunneling theory \cite{Figgins, Wolfle}. 

\begin{figure*}[t]
\begin{center}
\includegraphics[width=9cm]{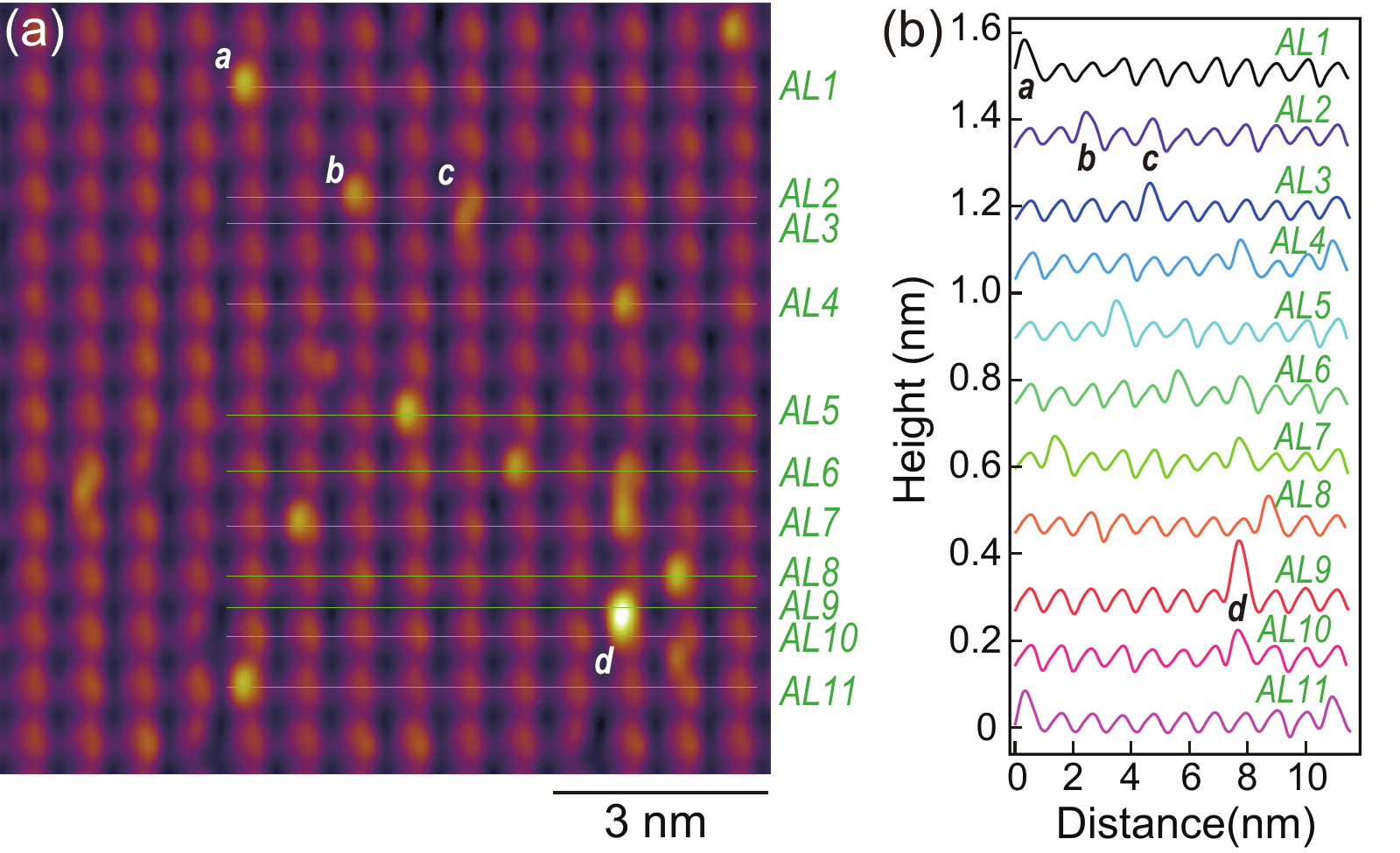}
\end{center}
\caption {(a) STM image of the surface shown in Fig. 2(c) of the main text,  showing the lines for the height profiles in (b).  (b) Height profiles along the lines $ALn$ on the surface shown in (a). Here,  $n$ is integer from 1 to 11.
}
\label{f7}
\end{figure*}

For the states in the hybridization gap of the SmB$_{6}$(001) surface, it was theoretically pointed out \cite{Alexandrov, Peters}  that the surface Kondo effect leads to the formation of a hybridized surface state whose Kondo temperature is an order of magnitude lower than the bulk temperature. On the present YbB$_{12}$(001)  surface, the surface Kondo state can be one of the possible origins of the observed central peak as well as  the topological surface state; the expected surface Kondo temperature is the same order as the temperature during the spectra measurements. 

Similar to the bulk Kondo state, the shape of the tunneling spectrum through the hybridized surface state can depend on the amplitude of the two tunneling paths to the localized 4$f $ state and conducting 5$d$ state. In the simplest case, as in the theories \cite{Maltseva, Figgins, Wolfle, Benlagra}, the amplitude to the 4$f$ state increases with decreasing the tip-surface distance. However, the amplitude should depends on the details of the surface atomic and electronic structures. Moreover, according to the theories \cite{Maltseva, Wolfle}, the increasing proximity of the STM tip and inelastic scattering of electrons with decreasing the tip-surface distance also change the hybridization, and thus, the spectrum shape. At present,  the parameters determining these changes have not been quantitatively discussed for this surface. This makes it difficult to analyze in detail the origin of the observed dependence of the tip-surface distance. Further theoretical studies of the surface electronic states and quantitative measurements of the spectra including at temperatures below the surface Kondo temperature are necessary for understanding the observed results.

The tip-surface-distance dependent STS measurements used in the present study can be a new method to study  the surface electronic states of the strongly correlated electron systems as theoretically suggested,  in addition to the analysis  of quasiparticle interference (QPI) patterns \cite{Pirie1}. The QPI observation is a useful method to study the surface band structure, but the pattern is not always observable even on flat surfaces \cite{Ruan,Jiao}. In the case of Surface\#1 in the present study, no surface state was detected through the QPI measurement at 5 K while the surface was flat and homogeneous.  The tip-surface-distance dependent STS is complementary to the QPI observations.

\section{Summary}

We have studied the atomic structure and local electronic states on the (001) surface of an YbB$_{12}$ crystal using STM/STS at 5 K. By annealing the crystal at 1200$^{\circ}$C for one hour, we successfully prepared a flat and well ordered YbB$_{12}$(001)-$c$(2$\times$2) surface, Surface\#1. The surface prepared by flash annealing at 1400$^{\circ}$C, Surface\#2, is also flat, but its local atomic structure is inhomogeneous: there are typical three kinds of local $c$(2$\times$2) structures. 

The observed local tunneling spectra on the surfaces are commonly decomposed into a broad co-tunneling lineshape and a central peak around $E_{F}$ while their shape depends on the local atomic structure. The central peak of Surface\#1 can be further decomposed into two Gaussian curves with common peak positions in the tip-surface-distance dependent spectra. The co-tunneling lineshape is attributed to the formation of the hybridization gap, and the central peak to the in-gap surface states as on the SmB$_{6}$(001) surface. 

The surface-state conduction in TKI  has been inferred based on electron transport measurements. In the present study, we have shown the energy position of the surface state depends on the local atomic structure on the atomically-disordered surface. In surface-state conduction, it is necessary to consider the change in surface state energy due to disorder.

In the case of SmB$_{6}$(001), STS studies at lower temperatures than 5 K have made clear high-resolution spectral features including the hybridization gap and surface state. Similarly for YbB$_{12}$(001), further studies by STS at temperatures below 5 K and high resolution photoelectron spectroscopy using a well-ordered homogeneous surface as in the present study are necessary to confirm the origins of the observed spectral features near $E_{F}$.

\begin{figure*}[t]
\begin{center}
\includegraphics[width=12cm]{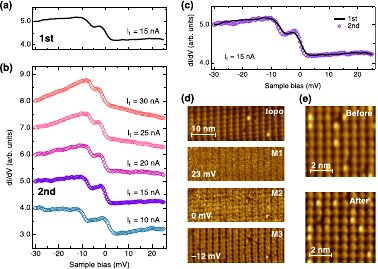}
\end{center}
\caption {(a) Tunneling spectrum on Surface\#1 at 5 K using  $V_{b}$ = + 40mV and  $I_{t}$ = 15 nA for fixing the STM tip. This was recorded in advance of the tip-surface-distance dependent spectroscopic measurements shown in Fig. 6. 
(b) Tip-surface-distance dependent spectroscopic measurements on Surface\#1 at 5 K (Fig. 6). Tunneling spectra were recorded with decreasing $I_{t}$ from 30 to 10 nA for fixing the STM tip. The color of tunneling spectrum recorded at  $I_{t}$ = 15 nA is emphasized. (c) Comparison of the tunneling spectra with $I_{t}$ = 15 nA shown in (a) and (b). (d) Topographic image (topo) and corresponding spatial maps of $dI/dV$ intensity (M1-M3) in tunneling spectrum at $I_{t}$ = 23, 0 and -12 mV (from top to bottom) on Surface\#1. The STM tip was fixed at  $I_{t}$ = 15 nA and $V_{b}$ = + 40 mV. (e) Topographic images taken before and after spectroscopic measurements in (c) using  $I_{t}$ = 1 nA and $V_{b}$ = + 1.0 V.
}
\label{f8}
\end{figure*}
\begin{acknowledgments}
This work was partly supported by JSPS KAKENHI, Grant Numbers 22K03482 and 23H01849, and  by the TEPCO Memorial Foundation. 

\end{acknowledgments}

\begin{figure*} [t]
\begin{center}
\includegraphics[width=10cm]{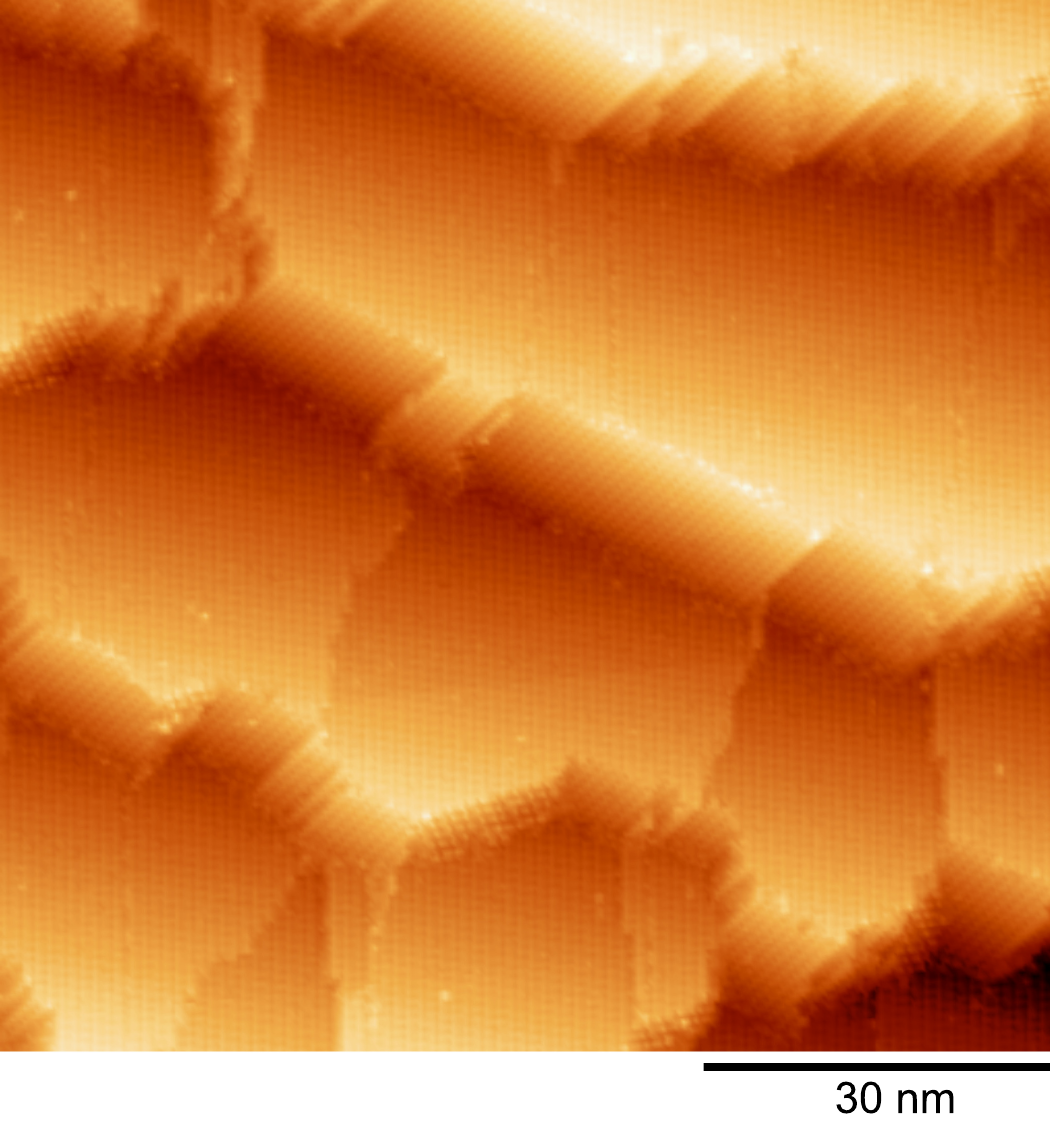}
\end{center}
\caption{High resolution STM image of Fig. 2(a) in the main text for Surface\#1. The sample bias voltage and the tunneling current are 0.5 V and 2 nA. Square arrangement of the atomic protrusions can be homogeneously seen on the surface of the terraces, indicating that the surface is homogeneously terminated.
}
\end{figure*}

\begin{figure} [t]
\includegraphics[width=6cm]{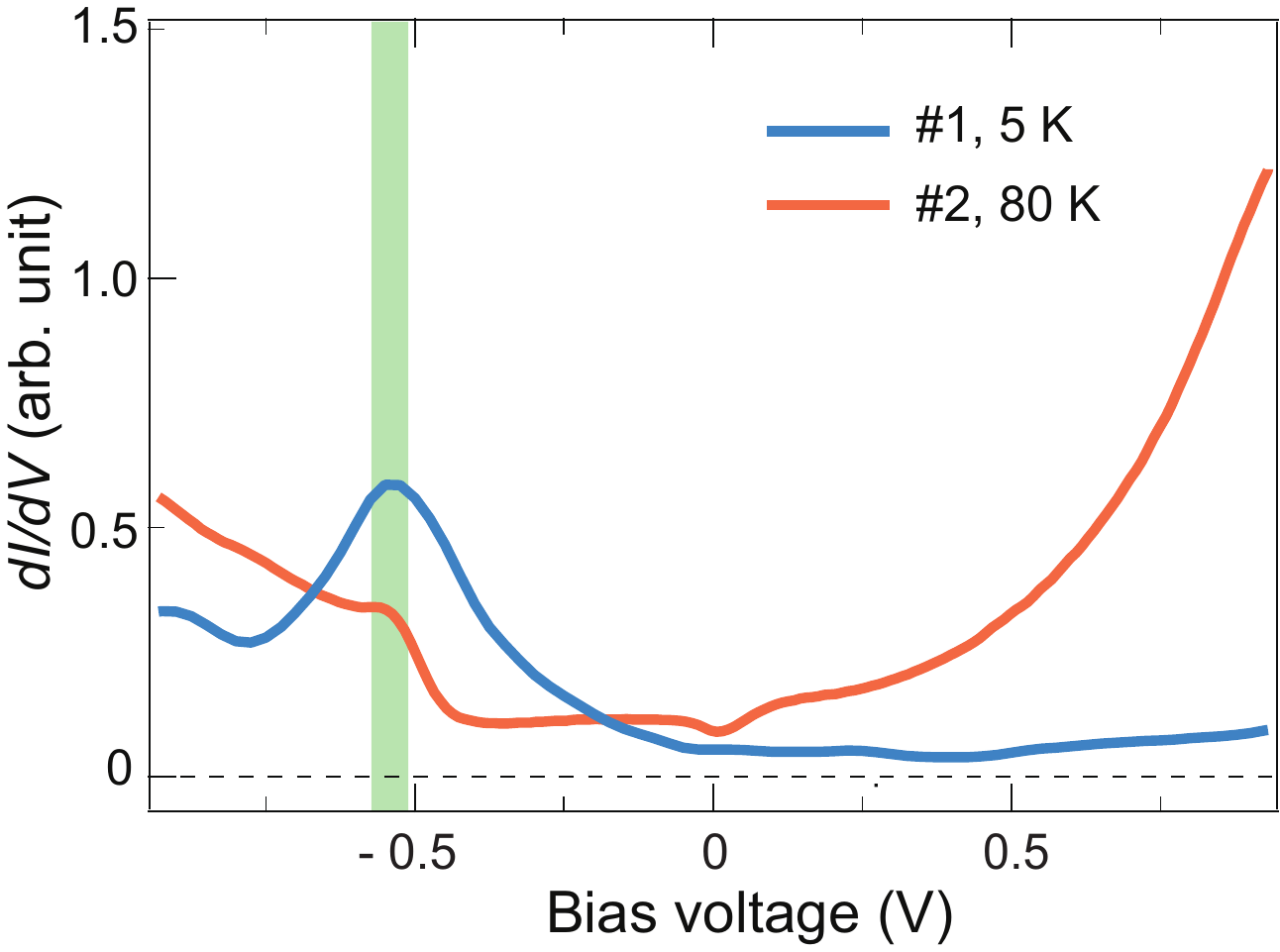}
\caption{Wide-range tunneling spectrum on Surface\#1 at 5 K with the spectrum on Surface\#2 at 80 K shown in Fig. 4(b) of the main text. A peak was also observed  just below the sample bias voltage of  $-$ 0.5 V (highlighted by green area) on Surface\#1 at 5 K.  The spectrum was measured using a lock-in amplifier with bias-voltage modulation. The modulation frequency was 719 Hz, and the amplitude was 20 mV. The STM tip was fixed using the sample bias voltage + 2.0 V and the tunneling current 3 nA.
}
\end{figure}

\appendix
\section {Line Height Profiles on Minor Protrusions}
Height profiles on the minor protrusions on Fig. 2(c) are given in Fig. 7(b) along the lines in Fig. 7(a).  On this surface, we can roughly classify the four kinds ($a, b, c, d$) of minor protrusions whose apparent heights are higher than the major protrusions. These minor protrusions can be attributed to the decomposed B or Yb atoms adsorbed on the major protrusions. For detailed discussion on the origin of minor protrusions, however, we need further experimental results such as bias-voltage dependent images and local tunneling spectra, and comparisons with the calculated local electronic structure using reasonable atomic structure models.

\section{Method of ARPES Measurements}
The photon energy used in the ARPES measurement is 16 eV and the sample temperature was kept at 8 K. 
The incident photon is linearly polarized and the electric field of the photons lies in the incident plane (so-called $p$ polarization) for the measurement.
The photoelectron kinetic energy at $E_{\rm F}$ was adjusted from the Fermi edge of the photoelectron spectra from a Ta foil attached to the sample. The overall energy resolution of the ARPES measurement was calibrated from the same Fermi edge to be 12 meV. 

\section{Tunneling Spectra Measurements for the Results Shown in Fig. 6.}
Figure 8(a) shows the spectrum on the major protrusion on Surface\#1 with $V_{b}$ = + 40 mV and $I_{t}$ = 15 nA for fixing the tip position. This was recorded just before the measurement series of the tunneling spectra shown in Fig. 6, and we call this the first spectrum. In the experiment, then we increased  $I_{t}$ to 30 nA, and started  measuring the series of the tunneling spectra with decreasing $I_{t}$ for fixing the tip position from 30 to 10 nA. The data shown in Fig. 8(b) are the same as those shown in Fig. 6(a). The spectrum shown in Fig. 8(b) for  $I_{t}$ = 15 nA was recorded after the measurement of that for $I_{t}$ = 20 nA, and we call this the second spectrum. The second spectrum is almost the same as the first one as shown in Fig. 8(c).  This confirms the reproducibility of the tunneling spectra. 

Figures 8(d) M1-M3 show the results of the $dI/dV$ intensity maps on the surface shown in the top panel of Fig. 8(d). This image was recorded just before measuring the series of the tunneling spectra. We show the $dI/dV$ maps at three values of the sample bias voltage in Fig. 8(d). The $dI/dV$ images are homogeneous on the regularly arranged major protrusions. These demonstrate the stability of the measurements and  reproducibility of the tunneling spectra. In Fig. 8(e), we show two topographic images of the surface with the same measuring condition. The surface images were not significantly changed while the surface areas were different. This also demonstrates the stability of the STM tip during the measurements.

\section{ Additional figures}
High resolution STM image of Fig. 2(a) in the main text for Surface\#1 is shown in Fig.9, and wide-range tunneling spectrum on Surface\#1 at 5 K is shown in Fig. 10.


\bibliography{reference}

\end{document}